\documentclass[aps,prl,twocolumn,superscriptaddress,longbibliography]{revtex4-1}
\usepackage{xspace}
\usepackage{bm,physics}
\usepackage{graphicx}
\usepackage{xcolor}
\usepackage{amsmath,amssymb,amsfonts,amsthm}
\usepackage[colorlinks=true,linkcolor=blue,anchorcolor=red,citecolor=blue,urlcolor=blue]{hyperref}
\usepackage{multirow}
\usepackage{diagbox}


\newcommand{\Mx}{\widetilde M_x}
\newcommand{\Ty}{\widetilde{T}_y}

\begin{document}

\title{Projective crystal symmetry in magnons of collinear-ordered anisotropic magnetic materials}

\author{Arist Zhenyuan Yang}
\affiliation{Department of Physics and HK Institute of Quantum Science \& Technology, The University of Hong Kong, Pokfulam Road, Hong Kong, China}

\author{Y. X. Zhao}
\email[]{yuxinphy@hku.hk}
\affiliation{Department of Physics and HK Institute of Quantum Science \& Technology, The University of Hong Kong, Pokfulam Road, Hong Kong, China}

\date{\today}

\begin{abstract}
Spin space groups provide a general framework for classifying magnetic orders and constraining magnon band structures. Here, we uncover a general mechanism for realizing projective crystal symmetry in the magnons of collinearly ordered anisotropic magnetic systems. When the symmetry group of a collinear magnetic order is a nonsplitting extension of its spatial symmetry group by a spin-only subgroup, the natural action of the spin-only subgroup as \(U(1)\) gauge transformations on the transverse magnons induces a nontrivial factor system for the spatial symmetry group. Consequently, the magnons transform under a projective, rather than an ordinary, representation of the crystal symmetry group. As an explicit realization, we construct an anisotropic XXZ antiferromagnet on a \(pm2m\) lattice whose N\'eel-ordered phase exhibits a momentum-space glide symmetry, a characteristic feature of projective crystal symmetry. Owing to an additional magnetic translation symmetry, the model lies at a critical point characterized by topological nodal points. Breaking this symmetry through appropriate perturbations drives the system into a gapped topological Klein-bottle phase. Our results establish nonsplitting spin space groups as a natural platform for realizing projective crystal symmetries and topological magnon phases in collinearly ordered anisotropic magnetic materials.
\end{abstract}

\maketitle

\begin{figure*}[t]
\centering
\includegraphics[width=1\textwidth]{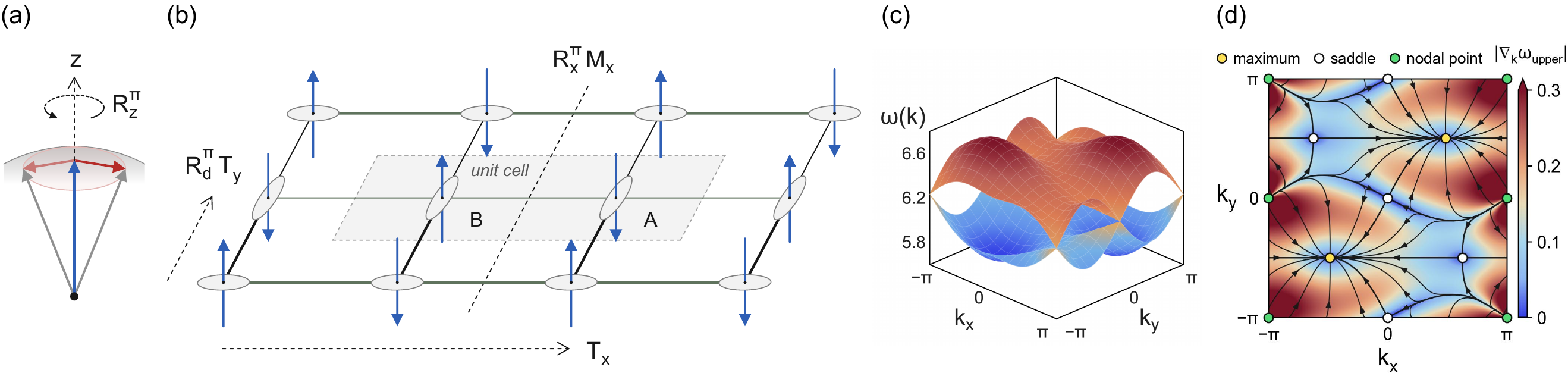}
\caption{General mechanism, model Hamiltonian and magnon bands. (a) A spin $\bm{S}_0$ along $z$ and its variation $\delta \bm{S}$. Visually, for the transverse component $\delta\bm{S}_{\perp}$, $R_z^\pi \delta\bm{S}_{\perp}=-\delta\bm{S}_{\perp}$. (b) The parent Hamiltonian $H$ and its N\'eel state. The symmetry operators are illustrated. In particular, $T_y$ is combined with $R_{d}^\pi$ that exchanges the coupling alternation along the $y$ dimension in the anisotropic model.
(c) Magnon band structure.  The adopted parameter values are given by $J_x=0.80$, $J_y=0.18$, $J_x\Delta_x=0.20$, $J_y\Delta_y=1.50$, $\mathcal K=-3$, $\delta_x=0.12$, $\delta_y=0.15$, and $D=-0.70$. (d) Group velocity field of the upper magnon band.  Yellow, white, and green dots mark sinks, saddle points, and nodal points, respectively.}
\label{fig:The-Figure}
\end{figure*}

\paragraph*{Introduction}
Spin space groups (SSGs) have recently attracted considerable attention in condensed matter physics~\cite{Liu2022PRX,Smejkal2022b,Xiao2024,ChenPRX2024,Jiang2024,Schiff2025}. They describe magnetic materials in which spin-orbit coupling is negligible~\cite{Brinkman1966,Liu2022PRX}, allowing internal spin rotations to be decoupled from spatial transformations of the lattice. This additional freedom substantially enriches the possible symmetry groups of magnetic orders: SSGs extend conventional space groups and magnetic space groups by incorporating independent spin-only symmetries~\cite{Brinkman1966,LitvinOpechowski1974,Litvin1977,Schiff2025}. Comprehensive enumerations of SSGs have now been established~\cite{Xiao2024,ChenPRX2024,Jiang2024}, and SSGs have been widely applied to the classification of magnetic structures~\cite{Smejkal2022a,McClartyRau2024,Zeng2024,Schiff2025Landau,LiuNature2026,SongOrder2026}; symmetry-enforced degeneracies and the topology of electronic and magnon bands~\cite{Liu2022PRX,Scheie2022Dirac,Corticelli2022,Scheie2022Exchange,SmejkalMagnons2023,Gohlke2023,Quasipart_SSG,ChenNature2025,Song2025Irreps,Parshukov2025,Sandratskii2025,Wu2025MagnonTransport,Liu2026chiralmagnon}; magnetic selection rules~\cite{Litvin1973,Lifshitz1998,LifshitzEvenDar2004,McClartyNeutrons2025}; and optical~\cite{CaoExcitons2025,Sivianes2025}, transport~\cite{LiuMultipolar2025,ZhuNLT2025}, and magnetoelectric responses~\cite{Watanabe2024,Duan2025AFEAM,Gu2025FESA}.

These enumerations essentially classify the symmetry group \(\mathcal{G}_{\bm{S}_0}\) of combined transformations \(Rg\) that leave a given magnetic order \(\bm{S}_0\) invariant, where \(g\) is a spatial transformation and \(R\) is a spin rotation. This construction assumes that the parent Hamiltonian is the isotropic Heisenberg Hamiltonian; consequently, \(\mathcal{G}_{\bm{S}_0}\) is always a subgroup of the symmetry group of the Hamiltonian. Under this assumption, \(\mathcal{G}_{\bm{S}_0}\) splits as a semidirect product of the spin-only subgroup \(\mathcal{S}\) and the magnetic space group \(G\)~\cite{LitvinOpechowski1974,Litvin1977,Xiao2024,ChenPRX2024,Jiang2024}. In other words, each element \(g\in G\) can be combined with an appropriate element \(R_g\in\mathcal{S}\) such that the set of combined transformations \(R_g g\) forms a subgroup of \(\mathcal{G}_{\bm{S}_0}\) isomorphic to \(G\).

This assumption, however, is too restrictive for broader applications involving anisotropic spin interactions~\cite{Corticelli2022,Schiff2025,Wan2026,YangtSSG2026}. Such interactions---including the Dzyaloshinskii--Moriya interaction~\cite{Dzyaloshinsky1958,Moriya1960}, exchange anisotropy~\cite{Yildirim1995,Jackeli2009,Nussinov2015,Rousochatzakis2024}, and single-ion anisotropy~\cite{AbragamBleaney1970,Sachidanandam1997}---are ubiquitous in real materials and may arise from spin-orbit coupling~\cite{Moriya1960,Shekhtman1992} or magnetic dipole--dipole interactions~\cite{DeBell2000}. In this more general setting, the symmetry group \(\operatorname{Sym}(H)\) of the parent Hamiltonian must be taken into account. The symmetry group \(\mathcal{G}_{\bm{S}_0,H}\) of the magnetic order then consists of the elements of \(\operatorname{Sym}(H)\) that leave \(\bm{S}_0\) invariant. Importantly, \(\mathcal{G}_{\bm{S}_0,H}\) need not split as a semidirect product.

In this work, we reveal a significant consequence of this nonsplitting structure for magnons excited above a collinear magnetic order: in general, the magnon Hamiltonian carries a projective, rather than an ordinary, representation of \(G\). The underlying mechanism is that the spin-only group \(SO(2)\) of the collinear magnetic order is represented as a \(U(1)\) gauge group of the transverse magnons because of their vectorial nature. The constraints imposed by spin space groups on magnon band structures have recently become a major focus of research~\cite{Corticelli2022,Gohlke2023,ChenNature2025}, particularly because of their relevance to topological magnons~\cite{McClarty2022review,Corticelli2023TQC,Karaki2023SI}. Our work broadens the scope of this field by extending ordinary crystal symmetries to projective crystal symmetries.

Projective crystal symmetry has recently emerged as an active area of research~\cite{Zhao2020,Zhao2021,chen2022brillouin,Xue2022,Li2022,ChenClass2023,Meng2023ProjectivePT,HerzogArbeitman2023Hofstadter,zhang2023general,Pu2023,Hu2024HigherOrder,Calugaru2025,zhang2025brillouin,ZhangYangZhao2025ProjectiveCrystalSymmetry}. General theories have been developed~\cite{zhang2023general,ChenClass2023,zhang2025brillouin}, and various realizations have been proposed in both artificial crystals~\cite{Xue2022,Li2022,Meng2023ProjectivePT,Pu2023,HuAcoustic2025,Teo2025Embedded,XiangMirror2026} and condensed matter systems~\cite{HerzogArbeitman2023Hofstadter,Xiao2024,Calugaru2025}. Our results establish magnons in systems with nonsplitting SSGs as a new platform in which projective crystal symmetries arise naturally.

A characteristic consequence of projective crystal symmetry is the emergence of momentum-space nonsymmorphic symmetries~\cite{zhang2023general}, which cannot occur in ordinary representations. In particular, a momentum-space glide reflection can reduce the two-dimensional Brillouin torus to a Klein bottle~\cite{chen2022brillouin}, a possibility that has recently attracted considerable interest~\cite{Li2023KleinQuadrupole,Pu2023,Wei2024KleinHOTI,Zhu2024KleinSpace,Shen2025KleinCircuit}. To demonstrate the capabilities of our platform, we construct an XXZ antiferromagnet on a \(pm2m\) lattice with an in-plane anisotropic coupling that alternates between adjacent rows. In its N\'eel-ordered phase, this model realizes the projective symmetry algebra associated with a Brillouin Klein bottle. More generally, our results demonstrate that projective symmetry algebras are essential for correctly analyzing the symmetries of magnon excitations in anisotropic magnetic systems.

\paragraph*{General mechanism}
Let us begin by formulating the general mechanism. For an SSG
\(\mathcal{G}_{\bm{S}_0,H}\), each element
\(g\in G\cong \mathcal{G}_{\bm{S}_0,H}/\mathcal{S}\) can be assigned an
SSG element \(R_g g\), where \(R_g\in O(3)\). In other words, we choose a
spin transformation \(R_g\in O(3)\) for each \(g\in G\). In general, however,
such an assignment does not preserve group multiplication and therefore does
not define a group homomorphism. Consequently, applying the assignment to the
product of two elements \(g_2,g_1\in G\) yields
\begin{equation}
	\label{eq:omega}
	R_{g_2}R_{g_1}
	=
	\omega(g_2,g_1)R_{g_2g_1}.
\end{equation}
Here, \(\omega(g_2,g_1)\in\mathcal{S}\), because
\(R_{g_2}R_{g_1}R_{g_2g_1}^{-1}\) is a spin-only transformation that leaves
\(\bm{S}_0\) invariant. The group \(\mathcal{G}_{\bm{S}_0,H}\) does not split
if there is no choice of the assignment \(g\mapsto R_g g\) for which
\(\omega(g_2,g_1)=1\) for all \(g_2,g_1\in G\).

Although the discussion above is general, we now specialize to the unitary
subgroup of \(\mathcal{G}_{\bm{S}_0,H}\) for a collinear magnetic order
\(\bm{S}_0\). Taking the direction of \(\bm{S}_{0,\bm{r}}\) as the local
\(z\) direction, the transverse spin fluctuations can be represented in terms
of magnon operators as
\begin{equation}
	S_{\bm{r}}^+
	\simeq
	\sqrt{2S}\,a_{\bm{r}},
	\qquad
	S_{\bm{r}}^-
	\simeq
	\sqrt{2S}\,a_{\bm{r}}^\dagger,
\end{equation}
where
$
	S_{\bm{r}}^\pm
	=
	S_{\bm{r}}^x
	\pm
	iS_{\bm{r}}^y.
$
The natural \(SO(2)\) action on the vectorial components
\(S_{\bm{r}}^x\) and \(S_{\bm{r}}^y\) then corresponds to a \(U(1)\) gauge
transformation of the transverse magnon operators:
\begin{equation}
	a_{\bm{r}}
	\mapsto
	e^{i\theta}a_{\bm{r}},
	\qquad
	a_{\bm{r}}^\dagger
	\mapsto
	e^{-i\theta}a_{\bm{r}}^\dagger.
\end{equation}
Thus, the spin-only group, as a subgroup of \(SO(2)\), carries the natural
\(U(1)\) representation \(\rho\). Equation~\eqref{eq:omega} then naturally
induces a factor system of \(G\),
\begin{equation}
	\nu(g_2,g_1)
	=
	\rho\bigl(\omega(g_2,g_1)\bigr)
	\in U(1).
\end{equation}
Consequently, \(G\) is represented projectively whenever the factor system
\(\nu\) is nontrivial.

\paragraph*{The magnon representation} To demonstrate the capability of this mechanism, we aim to construct a model on a rectangular lattice, so that the natural projective representation $\rho$ of the magnons around a collinear magnetic order can lead to the momentum-space glide reflection and therefore the Brillouin Klein bottle. For this purpose, it is sufficient to consider the spin-only group
\begin{equation}
	\mathcal{S}=C_{2z}=\{E,R_{z}^\pi\}
\end{equation}
generated by the $\pi$-rotation about the $z$ axis [see Fig.~\ref{fig:The-Figure}(a)], and the concerned space group $G$ is $pm$, which is generated by the primitive lattice translations $T_{x}$ and $T_y$, and the mirror symmetry $M_x$ inverting the $x$ coordinate. 

The only algebraic relation being modified by the factor system is 
\begin{equation}\label{eq:MT-alg}
	\rho(M_x)\rho(T_y)=-\rho(T_y)\rho(M_x).
\end{equation}
We can always require that $\rho(M_x)^2=1$ by appropriately choosing the phase of $\rho(M_x)$. As shown in Ref.~\cite{chen2022brillouin}, Eq.~\eqref{eq:MT-alg} means in momentum space $\rho(M_x)e^{ik_y b}\rho(M_x)^\dagger=-e^{ik_yb}=e^{i(k_y+G_y/2)b}$, and therefore $M_x$ not only inverts $k_x$ but simultaneously translates $k_y$ by a half of the reciprocal lattice constant $G_y$, namely it acts as a glide reflection on the reciprocal lattice.

To be specific, let us consider the N\'eel state,
\begin{equation}
 \bm{S}_{\mathrm{ns},\bm{r}}=\eta_{\bm{r}}S\,\hat{\bm z}, \quad \eta_{\bm{r}}=(-1)^{i_x+i_y},
\end{equation}
where $i_{x}$ and $i_{y}$ are integers with $\bm{r}=i_x \bm{e}_x+i_y\bm{e}_y$ coordinating the lattice sites [see Fig.~\ref{fig:The-Figure}(b)]. Clearly, $R_z^\pi$ leaves $\bm{S}_{\mathrm{ns}}$ invariant and is represented as 
\begin{equation}\label{eq:Rz}
	\rho(R_z^\pi)=-1
\end{equation}
by transverse magnons. $M_x$ and $T_{\bm{e}_y}$ both invert $\bm{S}_{\mathrm{ns}}$, namely mapping $\bm{S}_{\mathrm{ns}}$ to $-\bm{S}_{\mathrm{ns}}$. Therefore, each of them may be combined with a $\pi$-rotation about an in-plane axis to restore $\bm{S}_{\mathrm{ns}}$. Let us assign the in-plane axes $\bm{m}$ and $\bm{n}$, namely the SSG elements $\widetilde{M}_x=R^\pi_{\bm{m}}M_x$ and $\widetilde{T}_y=R^\pi_{\bm{n}}T_{\bm{e}_y}$, to $M_x$ and $T_y$, respectively. Thus, because of \eqref{eq:Rz}, if
\begin{equation}
	R_{\bm{m}}^\pi R_{\bm{n}}^\pi=R_{z}^{\pi}R_{\bm{n}}^\pi R_{\bm{m}}^\pi,
\end{equation} 
the representation operators $\rho(M_x)$ and $\rho(T_y)$ by magnons satisfy \eqref{eq:MT-alg}. A convenient choice is that $\bm{m}=\bm{e}_x	$ and $ \bm{n}=(\bm{e}_x+\bm{e}_y)/\sqrt{2}$, which can be straightforwardly verified by the defining matrices,
\begin{equation*}\label{eq:spinparts}
	R_x^{\pi}=\begin{bmatrix} 1&0&0\\ 0&-1&0\\ 0&0&-1 \end{bmatrix},
	R_{d}^{\pi}=\begin{bmatrix} 0&1&0\\ 1&0&0\\ 0&0&-1 \end{bmatrix}, R_z^{\pi}=\begin{bmatrix} -1&0&0\\ 0&-1&0\\ 0&0&1 \end{bmatrix}.
\end{equation*}
Here, $R_d^\pi$ denotes the $\pi$-rotation about $(\bm{e}_x+\bm{e}_y)/\sqrt{2}$.

Since we want the group algebraic relations of $T_x$ with $T_y$ and $M_x$ unchanged, we can define $T_x$ as $T_{2\bm{e}_x}$, namely the translation by $2\bm{e}_x$, which leaves $\bm{S}_{\mathrm{ns}}$ invariant. This can be realized by a dimerization of couplings along the $x$ direction in the parent Hamiltonian.

To recap, we assign the following SSG elements   
\begin{equation}
\widetilde{T}_x=T_{2\bm{e}_x},~ \widetilde{T}_y=R^\pi_{d}T_{\bm{e}_y},~ \widetilde{M}_x=R^\pi_{x}M_x,
\end{equation}
to the three generators of $pm$, respectively. Because of
\begin{equation}\label{eq:non-split}
	\widetilde{M}_x\widetilde{T}_y=R^\pi_z\widetilde{T}_y\widetilde{M}_x,
\end{equation}
the representation of $pm$ by transverse magnons satisfy the desired projective algebra Eq.~\eqref{eq:MT-alg}. Thus, the SSG $\mathcal{G}_{\bm{S},H}$ that we are interested in is the non-splitting extension of $pm$ by $C_{2z}$ specified by Eq.~\eqref{eq:non-split}.

We now explicitly formulate the representation of $pm$ by the transverse magnons. The transverse magnons can be represented by the Holstein--Primakoff (HP) bosons, as harmonic oscillation modes of the HP expansion. To do the expansion, we first rotate each magnetic moment $\bm{S}_{\bm{r}}$ with $\eta_{\bm{r}}=-1$ by $R_{d}^\pi$, leading to $\tilde{\bm{S}}_{\bm{r}}$ with all moments pointing to the $z$ direction. We can choose any in-plane axis to do the $\pi$ rotation, which does not affect the equivalence class of the factor system. The two orders are related by $\tilde{\bm{S}}_{\bm{r}}=O_{\bm{r}}\bm{S}_{\bm{r}}$ with $O_{\bm{r}}=R_d^\pi$ ($E$) for $\bm{r}$ with $\eta_{\bm{r}}=-1$ ($\eta_{{\bm{r}}}=1$).

Then, at site $\bm{r}$ the HP boson operators $a_{{\bm{r}}}$ and $a^\dagger_{{\bm{r}}}$ are defined by the transverse variation with respect to $\tilde{\bm{S}}$,
\begin{equation}
 \tilde{S}^{+}_{{\bm{r}}}\simeq\sqrt{2S}\,a_{{\bm{r}}},\quad \delta \tilde{S}^{z}_{{\bm{r}}}=-a^{\dagger}_{{\bm{r}}}a_{{\bm{r}}},
\end{equation}
where $\tilde{S}^{\pm}=\tilde{S}_x\pm i \tilde{S}_y$. Because of the frame transformation $O_{\bm{r}}$, a spin-space symmetry $(R,g)$ now acts on $\tilde{\bm{S}}$ as $(W_{\bm{r}}, g)$ with $W_{\bm{r}}=O_{\bm{r}}RO^{-1}_{g\bm{r}}$. Then, for any rotation $R$ about the axis of the magnetic order, $W_{\bm{r}}$ acts as a gauge transformation on the HP boson, and therefore
\begin{equation}\label{eq:phase}
	(W_{\bm{r}},g): a_{{\bm{r}}}\mapsto e^{\mathrm{i}\phi_{\bm{r}}}\,a_{g{\bm{r}}}.
\end{equation}
Particularly, for $\Mx$ and $\Ty$,
\begin{equation}\label{eq:realspace}
	\Mx\colon\ a_{{\bm{r}}}\mapsto -\mathrm{i}\,\eta_{{\bm{r}}}\,a_{M_x{\bm{r}}},
	\qquad
	\Ty\colon\ a_{{\bm{r}}}\mapsto a_{{\bm{r}}+\bm{e}_y},
\end{equation}
Thus, the magnon representation of $pm$ is given by
\begin{equation}\label{eq:MxA}
	\rho(M_x) a_{\bm{r}}=-\mathrm{i}\,\eta_{{\bm{r}}} a_{M_x\bm{r}},\quad \rho(T_y)a_{\bm{r}}=a_{\bm{r}+\bm{e}_y}.
\end{equation}
Then, it is straightforward to verify that the projective symmetry algebra \eqref{eq:MT-alg} is satisfied.


\paragraph*{The parent Hamiltonian}
We proceed to construct a parent Hamiltonian $H$, with coupling range up to the nearest neighbors and the N\'eel state as a ground state. In accord with our general framework, $H$ should preserve an SSG  $\mathrm{Sym}(H)$, so that $\mathcal{G}_{\bm{S}_{\mathrm{ns}},H}=\mathrm{Stab}(\bm{S}_{\mathrm{ns}})\cap \mathrm{Sym}(H)$ is the non-splitting extension of $pm$ by $C_{2z}$ above. 

The N\'eel state $\bm{S}_{\mathrm{ns}}$ preserves the spin-only group $O(2)$, consisting of all rotations about the $z$ axis and mirror reflections whose mirror plane containing the $z$ axis.  To achieve $\mathcal{G}_{\bm{S}_{\mathrm{ns}},H}=\mathrm{Stab}(\bm{S}_{\mathrm{ns}})\cap \mathrm{Sym}(H)$, we need to design anisotropic spin couplings so that only the subgroup $C_{2z}$ of $O(2)$ is preserved and simultaneously the nearest-neighbor bond pattern only preserves the space group $pm$. In addition, dynamically the N\'eel order $\bm{S}_{\mathrm{ns}}$ should be a ground state.

All these criteria can be realized by modifying the XXZ model with additional terms, and the Hamiltonian is given by
\begin{align}\label{TheHam}
	H = H_{XXZ} &+ \sum_{\langle ij\rangle_\mu}(-1)^{i_y}
	\delta_\mu\big(S_i^xS_j^x-S_i^yS_j^y\big)\notag\\
&+ \sum_{\langle ij\rangle_x}(-1)^{i_y}D\,
	\hat{\bm z}\cdot(\bm S_i\times\bm S_j),
\end{align}
with 
\begin{equation*}
	H_{XXZ} = \sum_{\langle ij\rangle_{\mu}} J_{\mu}
	\big( S_i^xS_j^x + S_i^yS_j^y + \Delta_\mu\, S_i^zS_j^z \big)
	+ \mathcal{K}\sum_i\big(S_i^z\big)^2.
\end{equation*}
Here, $\langle ij\rangle_{\mu}$ runs over all nearest-neighbor bonds with the dimensions indicated by $\mu=x,y$. For $J_\mu>0$, $\Delta_\mu>0$ and $\mathcal K<0$, the N\'eel state $\bm{S}_{\mathrm{ns}}$ is a ground state if 
\begin{equation}
		J_x\Delta_x+J_y\Delta_y-\mathcal K>J_x+J_y+|\delta_x|+|\delta_y|+|D|,
	\label{eq:condNeel}
\end{equation}
as shown in the End Matter. The Hamiltonian and the N\'eel state are illustrated in Fig.~\ref{fig:The-Figure}(b).


It is straightforward to show that $H$ preserves all symmetries of $\mathcal{G}_{\bm{S}_{\mathrm{ns}},H}$. Moreover, the spin-only subgroup $\mathcal{S}_H$ of $\mathrm{Sym}(H)$ contains the spin inversion, which is realized by time-reversal, in addition to $R_z^\pi$. Consequently, $\mathrm{Sym}(H)/\mathcal{S}_H\cong pm$. Since the N\'eel state $\bm{S}_{\mathrm{ns}}$ breaks time reversal symmetry, we have verified that $\mathcal{G}_{\bm{S}_{\mathrm{ns}},H}=\mathrm{Stab}(\bm{S}_{\mathrm{ns}})\cap \mathrm{Sym}(H)$. Thus, transverse magnons as excitations of $H$ over the N\'eel order $\bm{S}_{\mathrm{ns}}$ should projectively represent the space group $pm$, with the projective symmetry algebra \eqref{eq:MT-alg}.

\paragraph*{Glide reflection in magnon bands}
We now examine the momentum-space glide reflection symmetry of the magnon bands, as a direct consequence of Eq.~\eqref{eq:MT-alg}. 

The lattice translation symmetries $\widetilde{T}_x$ and $\widetilde{T}_y$ specify that each unit cell contains two magnetic moments, and we may label them by $A$ and $B$, as illustrated in Fig.\ref{fig:The-Figure}(b).  Let the integer pair $(m,n)$ coordinates unit cells. Then, the magnetic moments are labeled by $(\alpha, (m,n))$ with $\alpha= A, B$, i.e., $(A, (m,n))$ [$(B,(m,n))$] labels the magnetic moment at $i=(2m,n)$ [$i=(2m+1,n)$]. Accordingly, we perform the following Fourier transform,
\begin{equation}\label{eq:Fourier}
	a_{\alpha, \bm k}=\frac{1}{\sqrt N}\sum_{m,n} e^{-\mathrm{i}(k_xm+k_yn)}\,a_{\alpha,(m,n)}.
\end{equation}
Here, $N$ counts the unit cells, and we have set the translational constants to be one for simplicity.

The BdG Hamiltonian for the magnons takes the general form $H_{\mathrm{sw}}=E_{0}+\tfrac12\sum_{\bm k}
\Psi(\bm{k})^\dagger 	\mathcal{H}(\bm k)
\Psi(\bm{k})$, where the Nambu spinor $\Psi(\bm{k})=(a_{A,\bm k},a_{B,\bm k},a^\dagger_{A, -\bm k}, a^\dagger_{B, -\bm k})^{\mathrm T}$ and the one-particle BdG Hamiltonian takes the general form,
\begin{equation}\label{eq:swBdGHam}
	\mathcal{H}(\bm k)
	=\begin{bmatrix}
		h(\bm k)&\Delta(\bm k)\\ \Delta(\bm k)^\dagger&h(-\bm k)^T
	\end{bmatrix}.
\end{equation}
It is straightforward to derive that 
\begin{equation}
	h(\bm k)=
	\begin{bmatrix}
		\varepsilon_0+2\delta_y\sin k_y &
		-\mathrm{i}\delta_x u(k_x)^{*}\\
		\mathrm{i}\delta_x u(k_x) &
		\varepsilon_0-2\delta_y\sin k_y
	\end{bmatrix},
\end{equation}
where $\varepsilon_0=2(J_x\Delta_x+J_y\Delta_y)-\mathcal{K}$ and $u(k_x)=1+e^{\mathrm{i}k_x}$,  and 
\begin{equation}
	\Delta(\bm k)=
	\begin{bmatrix}
		2\mathrm{i}J_y\cos k_y& \chi(k_x)\\
		\chi(-k_x) & 2\mathrm{i}J_y\cos k_y
	\end{bmatrix},
\end{equation}
where $\chi(k_x)=D(1-e^{-\mathrm{i}k_x}) +\mathrm{i}J_x(1+e^{-\mathrm{i}k_x})$.

We proceed to consider the symmetry transformations. Since lattice translations have been diagonalized in momentum space, we only need to consider the mirror reflection $M_x$. Translating Eq.~\eqref{eq:MxA} into the sublattice notation leads to
\begin{equation}
	\rho(M_x)\psi_{(m,n)}=(-1)^n\sigma_2\psi_{(-m,n)}
\end{equation}
Here, $\psi_{(m,n)}=(a_{A,(m,n)}, a_{B,(m,n)})^T$, and the Pauli matrices $\sigma_i$ act in the sublattice space. Then, the Fourier transform \eqref{eq:Fourier} leads to
\begin{equation}
	\rho(M_x)\psi(k_x,k_y)=\sigma_2\psi(-k_x,k_y+\pi).
\end{equation}
Since $\Psi(\bm{k})=(\psi(\bm{k})^T, \psi(\bm{-k})^\dagger)^T$, $M_x$ transforms the Nambu spinor as
\begin{equation}
	\rho(M_x) \Psi(k_x,k_y)= U_{M_x}\Psi(-k_x,\,k_y+\pi)
\end{equation}
with $U_{M_x}=\tau_3\otimes \sigma_2$. Here, the Pauli matrices $\tau_i$ act in the particle-hole space.

It is straightforward to show that 
$\sigma_y h(\bm k)\sigma_y=h(-k_x,k_y+\pi)$ and
$-\sigma_y\Delta(\bm k)\sigma_y=\Delta(-k_x,k_y+\pi)$. Thus, the one-particle BdG Hamiltonian satisfies the glide reflection symmetry,
\begin{equation}\label{eq:Symm_H}
	U_{M_x}\mathcal{H}(k_x,k_y)U_{M_x}^\dagger= \mathcal{H}(-k_x,k_y+\pi),
\end{equation}
as a result of the projective symmetry algebra~\eqref{eq:MT-alg}.

Because of \eqref{eq:Symm_H}, the $\omega$ band structure should be invariant under the glide reflection in momentum space, as seen from Fig.~\ref{fig:The-Figure}(c). For the transport of magnons, the group velocity $\nabla_{\bm{k}}\omega(\bm{k})$ satisfies 
\begin{equation}\label{eq:Grp_V}
	(v_x(\bm{k}), v_y(\bm{k}), v_z(\bm{k}))=(-v_x(\tilde{\bm{k}}), v_y(\tilde{\bm{k}}), v_z(\tilde{\bm{k}})),
\end{equation}
in accord with the invariance of $\omega(\bm{k})$. Here, $\tilde{\bm{k}}$ is the image of $\bm{k}$ under the glide reflection. As illustrated in Fig.~\ref{fig:The-Figure}(d), the vector field of group velocity respects the glide reflection symmetry, satisfying Eq.~\eqref{eq:Grp_V}. In particular, the sinks, saddle points and nodal points are related by the glide reflection, respectively.


\paragraph*{Magnon Klein bottle insulator}
The magnon model has two nodal points in the Brillouin zone. They are protected by an additional anti-unitary symmetry $\mathcal{T}T_{\bm{e}_x}$, the combination of the translation by $\bm{e}_x$ and time-reversal $\mathcal{T}$. Clearly, the magnetic order $\bm{S}_{\mathrm{ns}}$ and the Hamiltonian \eqref{TheHam} are invariant under $\mathcal{T}T_{\bm{e}_x}$, and therefore the magnon Hamiltonian preserves $\mathcal{T}T_{\bm{e}_x}$. Since $(\mathcal{T}T_{\bm{e}_x})^2=T_x$, the square of its symmetry operator in momentum space equals $e^{ik_x}$. As $\mathcal{T}T_{\bm{e}_x}$ inverts $\bm{k}$, four inversion-invariant wave vectors preserve $\mathcal{T}T_{\bm{e}_x}$, and the two with $k_x=\pi$ host the twofold Kramers degeneracy, respectively, leading to the nodal points in the band structure.


To realize the Klein-bottle insulator~\cite{chen2022brillouin}, we can add the perturbation $\lambda_1\sum_{{\bm{r}}}(S^{v}_{{\bm{r}}})^2$ to the Hamiltonian \eqref{TheHam}, with $\hat v_{{\bm{r}}}=[\bm{e}_x+(-1)^{i_x}\bm{e}_y]/\sqrt2$ and $S^{v}_{{\bm{r}}}=\bm S_{{\bm{r}}}\cdot\hat v_{{\bm{r}}}$, to break  $\mathcal{T}T_{\bm{e}_x}$ and therefore open the bulk gap. At quadratic order it modifies the BdG blocks as
\begin{align}
	h(\bm k)\to h(\bm k)+\lambda_1\sigma_0,\qquad
	\Delta(\bm k)\to\Delta(\bm k)+\mathrm{i}\lambda_1\sigma_z.
\end{align}
The lower band $\varphi_1(\bm k)$  carries the connection~\cite{Shindou2013}
\begin{equation}
	\mathcal A_\mu(\bm k)=\mathrm{i}\,\langle\varphi_1(\bm k)|\Sigma_z|
	\partial_{k_\mu}\varphi_1(\bm k)\rangle.
\end{equation}
Then, the Berry curvature $\Omega=\partial_{k_x}\mathcal A_y-\partial_{k_y}\mathcal A_x$ and the Zak phase for each $k_x$-subsystem is given by $\gamma(k_y)=\oint dk_x\,\mathcal A_x(k_x,k_y)$. The topological invariant is given by 
\begin{equation}\label{eq:nu}
	\nu=\frac{1}{2\pi}\int_{\tau_{1/2}} d^2k~\Omega(\bm k)
	+\frac{1}{\pi}\gamma(0)\quad(\mathrm{mod}\,2),
\end{equation}
where $\tau_{1/2}$ is the lower half Brillouin zone with $k_y$ in $[-\pi,0]$ and $\gamma(0)$ is the Zak phase of the $k_x$-subsystem with $k_y=0$. For small $\lambda_1$, the topological invariant is nontrivial if $\lambda_1>0$ and trivial if $\lambda_1<0$. Therefore, the magnon model with nodal points is at the critical point of the topological phase transition. Twisted edge modes on a slab geometry with edges along the $y$ dimension appear in the topological Klein insulator phase.

\paragraph*{Summary and discussion}
In summary, we have uncovered a general mechanism for realizing projective crystal symmetries in magnons excited above collinear magnetic orders in anisotropic materials. This mechanism arises from a nonsplitting spin space group together with the natural Abelian representation of its spin-only subgroup carried by magnons. It is fundamentally distinct from the previously proposed mechanism for realizing projective crystal symmetries through SSGs in spin-\(1/2\) systems, in which the factor system originates from the quantum nature of spin-\(1/2\) and the double covering \(SU(2)\to SO(3)\)~\cite{Xiao2024}. By contrast, the magnetic moments considered here transform according to the classical vector representation of \(SO(3)\). Our work places magnons within the broader framework of projective crystal symmetry and may thereby further enrich the landscape of topological magnon bands, as demonstrated by our example realizing a Klein-bottle phase.


\bibliography{projective_magnon_reference}

\section*{End Matter}

\paragraph*{Classical ground state.}
Let the spins be classical vectors of length $S$, with $J_\mu>0$, $\Delta_\mu>0$, and $\mathcal K<0$ as in the main text, and let $N_{\rm s}$ be the number of sites. We show that the N\'eel state $\bm S_{\mathrm{ns}}=\eta_{\bm r}S\hat{\bm z}$, $\eta_{\bm r}=(-1)^{i_x+i_y}$, is the ground state of Eq.~\eqref{TheHam} if
\begin{equation}
J_x\Delta_x+J_y\Delta_y-\mathcal K>J_x+J_y+|\delta_x|+|\delta_y|+|D| .
\label{eq:condEM}
\end{equation}
Writing $\bm S_{\bm r}=S(\sin\theta_{\bm r}\cos\phi_{\bm r},\,\sin\theta_{\bm r}\sin\phi_{\bm r},\, \cos\theta_{\bm r})$, the energy of a bond $\langle ij\rangle_\mu$ is
\begin{equation}
\begin{aligned}
E_{ij}=S^2\big[&J_\mu\Delta_\mu\cos\theta_i\cos\theta_j+\sin\theta_i\sin\theta_j\big(J_\mu\cos(\phi_i-\phi_j)\\
&\ \pm\delta_\mu\cos(\phi_i+\phi_j)\pm D_\mu\sin(\phi_j-\phi_i)\big)\big],
\end{aligned}
\label{eq:bond}
\end{equation}
with $D_x=D$, $D_y=0$, and the upper (lower) sign for bonds starting on even (odd) rows. From $|J_\mu\cos(\phi_i-\phi_j)\pm\delta_\mu\cos(\phi_i+\phi_j)\pm D_\mu\sin(\phi_j-\phi_i)| \le\Lambda_\mu\equiv J_\mu+|\delta_\mu|+|D_\mu|$, $\cos\theta_i\cos\theta_j\ge-\tfrac12(\cos^2\theta_i+\cos^2\theta_j)$, and $\sin\theta_i\sin\theta_j\le\tfrac12(\sin^2\theta_i+\sin^2\theta_j)$, we get
\begin{equation}
\begin{aligned}
E_{ij}\ge-S^2\Big[J_\mu\Delta_\mu\,\frac{\cos^2\theta_i+\cos^2\theta_j}{2}+\Lambda_\mu\,\frac{\sin^2\theta_i+\sin^2\theta_j}{2}\Big],
\end{aligned}
\label{eq:bondbound}
\end{equation}

We now sum over all bonds. Each site belongs to two $x$ bonds and two $y$ bonds, so $\cos^2\theta_{\bm{r}}$ appears with weight $J_x\Delta_x+J_y\Delta_y$ and $\sin^2\theta_{\bm{r}}$ with weight $\Lambda_x+\Lambda_y$. Adding the single-ion energy $\mathcal{K}S^2\cos^2\theta_{\bm{r}}$ of each site and using $\cos^2\theta=1-\sin^2\theta$, we obtain
\begin{equation}
\begin{aligned}
E\ge-&(J_x\Delta_x+J_y\Delta_y-\mathcal{K})N_{\rm s}S^2\\
+&(J_x\Delta_x+J_y\Delta_y-\mathcal{K}-\Lambda_x-\Lambda_y)\,S^2\sum_{\bm{r}}\sin^2\theta_{\bm{r}}.
\end{aligned}
\label{eq:bound}
\end{equation}
Since Eq.~\eqref{eq:condEM} is just $J_x\Delta_x+J_y\Delta_y-\mathcal K-\Lambda_x-\Lambda_y>0$, the last term is nonnegative, so Eq.~\eqref{eq:bound} gives $E\ge E_{\rm{ns}}\equiv-(J_x\Delta_x+J_y\Delta_y-\mathcal K)N_{\rm s}S^2$. The two N\'eel states $\bm S_{\rm{ns}}=\pm\eta_{\bm r}S\hat{\bm z}$ have exactly this energy, $-J_\mu\Delta_\mu S^2$ per bond and $\mathcal KS^2$ per site, and are therefore ground states. Conversely, $E=E_{\rm {ns}}$ forces $\sin\theta_{\bm r}=0$ at every site by Eq.~\eqref{eq:bound}, so all spins point along $\pm\hat{\bm z}$ and $E=\mathcal KN_{\rm s}S^2+S^2\sum_{\langle ij\rangle_\mu}J_\mu\Delta_\mu\cos\theta_i\cos\theta_j$ with $\cos\theta_{\bm r}=\pm1$, which equals $E_{\rm {ns}}$ only if $\cos\theta_i\cos\theta_j=-1$ on every bond. 

\end{document}